\documentclass[letterpaper,10pt]{article} 

\usepackage{amsmath,amssymb}
\usepackage{opticameet3} %

\newcommand\authormark[1]{\textsuperscript{#1}}

\usepackage[colorlinks=true,bookmarks=false,citecolor=blue,urlcolor=blue]{hyperref} 
\usepackage[font={footnotesize}]{caption}

\usepackage[nohyperlinks,nolist]{acronym}
\usepackage{booktabs}
\usepackage{pgfplots}
\usepgfplotslibrary{groupplots}  %
\pgfplotsset{compat=1.18}
\usepackage{caption}
\usepackage{bm}
\usetikzlibrary{positioning, arrows.meta, shapes.geometric, angles}
\usepackage{siunitx}

\DeclareMathOperator{\rect}{rect}
\DeclareMathOperator{\relu}{ReLU}

\newlength{\ww}
\newlength{\pw}%
\newlength{\ph}%
\newlength{\hs}%
\newlength{\vs}%
\acrodef{MLP}[MLP]{multi-layer perceptron}
\acrodef{KAN}[KAN]{Kolmogorov-Arnold network}
\acrodef{CNN}[CNN]{convolutional neural network}
\acrodef{ROP}[ROP]{received optical power}
\acrodef{sps}[sps]{samples per symbol}
\acrodef{MSE}[MSE]{mean squared error}
\acrodef{LR}[LR]{learning rate}
\acrodef{rvms}[rvms]{real-valued multiplications per symbol}
\acrodef{BER}[BER]{bit error rate}
\acrodef{IMDD}[IMDD]{intensity modulation and direct detection}
\acrodef{GRU}[GRU]{gated recurrent unit}
\acrodef{ANN}[ANN]{artificial neural network}
\acrodef{FIR}[FIR]{finite impulse response}
\acrodef{LUT}[LUT]{lookup table}
\acrodef{MSB}[MSB]{most significant bit}
\acrodef{STE}[STE]{straight-through estimator}
\acrodef{FFE}[FFE]{feed-forward equalizer}
\acrodef{DFE}[DFE]{decision-feedback equalizer}
\acrodef{rvmb}[rvmb]{real-valued multiplications per bit}
\acrodef{rvab}[rvab]{real-valued additions per bit}
\acrodef{ML}[ML]{machine learning}
\acrodef{NN}[NN]{neural network}
\acrodef{VNLE}[VNLE]{Volterra non-linear equalizer}
\acrodef{MLSE}[MLSE]{maximum-likelihood sequence estimation}
\acrodef{CPON}[CPON]{coherent PON}
\acrodef{VHSP}[VHSP]{very-high-speed PON}
\acrodef{mb}[mb]{multiplications per bit}
\acrodef{ab}[ab]{additions per bit}

\acrodef{CD}[CD]{chromatic dispersion}

\acrodef{DFB}[DFB]{distributed-feedback laser}
\acrodef{DSP}[DSP]{digital signal processing}

\acrodef{EAM}[EAM]{electro-absorption modulator}

\acrodef{FPGA}[FPGA]{field-programmable gate array}

\acrodef{SSMF}[SSMF]{standard single-mode fiber}
\acrodef{SOA}[SOA]{semiconductor optical amplifier}
\acrodef{SNR}[SNR]{signal-to-noise ratio}

\acrodef{NRZ}[NRZ]{non-return-to-zero}

\acrodef{ONU}[ONU]{optical network unit}
\acrodef{OLT}[OLT]{optical line terminal}
\acrodef{OOK}[OOK]{on-off-keying}

\acrodef{PAM4}[PAM4]{4-ary pulse amplitude modulation}
\acrodef{PON}[PON]{passive optical network}

\acrodef{VOA}[VOA]{variable optical attenuator}

\usepackage[rgb]{kitcolors}

\begin{document}

\title{Kolmogorov-Arnold-based Multiplier-free Non-linear Equalization Algorithms for 112~Gb/s PAM4 PONs}

\author{Rodrigo Fischer,\authormark{1,*} Patrick Matalla,\authormark{2} Sebastian Randel,\authormark{2} and Laurent Schmalen\authormark{1}}

\address{\authormark{1}Communications Engineering Lab (CEL), Karlsruhe Institute of Technology, 76131 Karlsruhe, Germany\\
\authormark{2}Institute of Photonics and Quantum Electronics (IPQ), Karlsruhe Institute of Technology, 76131 Karlsruhe, Germany}%

\email{\authormark{*}\texttt{rodrigo.fischer@kit.edu}} %

\begin{abstract}
We propose two novel non-linear multiplier-free equalization algorithms based on Kolmogorov-Arnold networks. We demonstrate our methods in a 112~Gb/s PAM4 C-band PON experiment, showcasing reliable low-complexity equalization.
\end{abstract}
\vspace{0pt}
\section{Introduction}

\acresetall

With 50G-PON already standardized, the ITU-T is now studying solutions for \acp{VHSP}, targeting a service capacity of 200~Gb/s. The use of cheap \acp{EAM} at the \ac{ONU} and \acp{SOA} at the \ac{OLT} \cite{NEW_vhsp25} motivates the investigation of resource-efficient non-linear \ac{DSP} equalization algorithms. These have to compensate the combined effects of the \ac{EAM} non-linear transfer function, the \ac{SOA} pattern-dependent non-linear distortion when driven into saturation, and \ac{CD} combined with square-law detection.

Previous solutions include equalizers based on \acp{GRU} \cite{huang22, Murphy:24}, \acp{CNN} \cite{lau24, ecocCNN}, and \acp{KAN} \cite{kanfischer}. To reduce complexity of non-linear \ac{DSP} even further, multiplier-free solutions become attractive, as shown in \ac{ML} applications \cite{addercnn, NEURIPS2020_1cf44d79, lutkan}. Adder-based architectures have been demonstrated for O-band \ac{IMDD} systems \cite{addercnn}.

In this work, we present two novel multiplier-free approaches inspired by the \ac{KAN} architecture \cite{liu2024kan}. We evaluate the proposed equalizers in a 112~Gb/s C-band upstream transmission \ac{IMDD} experiment \cite{kanfischer}, and compare them with existing multiplier-free baselines \cite{addercnn, NEURIPS2020_1cf44d79, lutkan} and with state-of-the-art equalization techniques such as \acp{FFE}, \acp{DFE}, \acp{VNLE}, and \acp{CNN} \cite{ecocCNN, lau24}.

\section{Multiplier-free Equalizers}

The proposed multiplier-free schemes are based on the \ac{KAN} architecture \cite{liu2024kan}. Originally proposed to explore explainability of machine learning models and to help derive analytical expressions for underlying structures in data, \acp{KAN} have drawn attention due to their potential to outperform conventional neural networks with the same number of neurons. Furthermore, their inherent design based on scalar non-linear functions makes them attractive for efficient \ac{LUT}-based hardware accelerators \cite{lutkan, fpgakan}. Notably, their compact non-linear nature has inspired their use in non-linear equalization in optical communication systems \cite{kanfischer, kanofc26}.

\Acp{KAN} do not necessarily require multiplications like conventional neural networks. They only require trainable non-linear activation functions. How these functions are made trainable, what function space they cover, and how they are implemented in hardware can be taken into account during the design process. We consider a convolutional \ac{KAN}, where the output of the $\ell$-th layer at time $t$ and channel $c'$ is $x_{t,c'}^{(\ell+1)}=\sum_{k=0}^{K-1}\sum_{c=0}^{C_\text{in}-1}\phi_{c',c,k}^{(\ell)}(x_{t-k,c}^{(\ell)})$. Typically, each activation $\phi_{c',c,k}^{(\ell)}(x)$ is a linear combination of $G$ local basis functions, i.e., $\phi(x)=\sum_{i=0}^{G-1}a_iB(x-x_i)$, $x_i=x_0+i\Delta x$ with center spacing $\Delta x$. Typically, evaluating $\phi(x)$ requires multiplications. These can however be avoided by approximating $\phi(x)$ using \acp{LUT}, as in LUT-KANs \cite{lutkan}. However, the training process in this case is not approximation-aware, and this approach usually requires large amounts of storage to maintain model precision. We propose two novel multiplier-free classes of functions $\phi(x)$, which incorporate the multiplier-free constraints during training and which are more storage efficient than LUT-KANs.

\smallskip

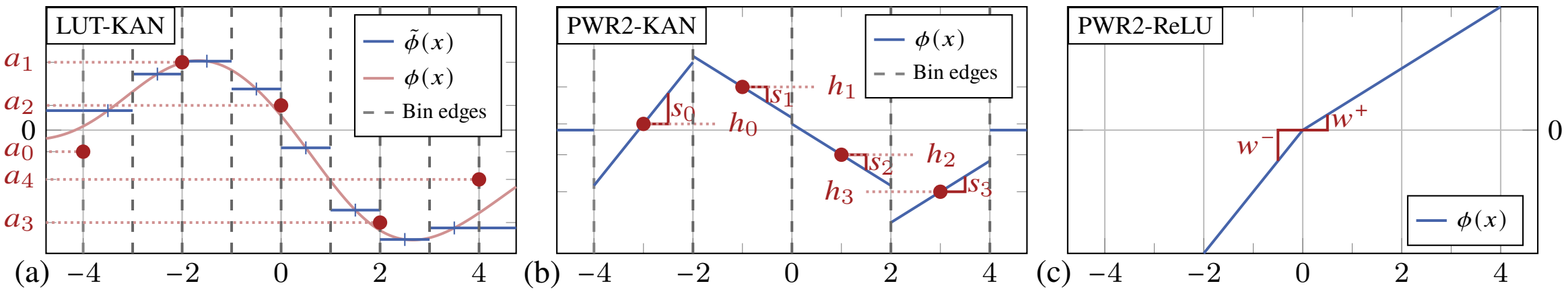
\begin{figure}[t]
    \centering
    \begin{tikzpicture}[
    thick/.style={line width=0.75pt}
]

    \footnotesize

    \def\slope#1#2#3{%
      \coordinate (B) at (axis cs:#1,#2);
      \coordinate (C) at (axis cs:{#1+0.5},{#2});
      \coordinate (D) at (axis cs:{#1+0.5},{#2+#3*0.5});
      \path[draw, KITred, thick] (B) -- (C) -- (D);}
    
    \def\ha{-0.35}\def\hb{1.1}\def\hc{0.4}\def\hd{-1.5}\def\he{-0.8}
    \def\sig{1.41421}
    \def\ta{0.1}\def\tb{0.7}\def\tc{-0.4}\def\td{-1.0}
    \def\ma{1}\def\mb{-0.5}\def\mc{-0.5}\def\md{0.5}
    \def\mneg{1}\def\mpos{0.5}
    
    \tikzset{
    declare function={
      g(\x,\c,\h,\s) = \h*exp(-(\x-\c)^2/(2*\s^2));
      f(\x) = g(\x,-4,\ha,\sig) + g(\x,-2,\hb,\sig) + g(\x,0,\hc,\sig)
            + g(\x,2,\hd,\sig)  + g(\x,4,\he,\sig);
    }
    }
    \pgfplotsset{
    base/.style={
      width=6.2cm, height=4cm,
      axis lines=box,
      axis line style={-stealth},
      ytick={0},
      minor x tick num=1,
      clip=false,
      grid=major,
      legend style={
        inner sep=2pt,
        font=\fontsize{6pt}{6pt}\selectfont,
      },
      legend image code/.code={
        \draw[#1] (0cm,0cm) -- (0.3cm,0cm);
      }
    },
    }

\begin{axis}[
name=p1, base,
xmin=-4.75, xmax=4.75, ymin=-2, ymax=2,
xtick={-4,-2,0,2,4},
yticklabels={0},
minor ytick={\ha, \hb, \hc, \hd, \he},
yticklabel pos=left,
legend cell align={left},
legend pos=north east,
]
    \addplot[KITblue, thick] coordinates {(-4.75,{f(-3.5)}) (-4,{f(-3.5)})};
    \addplot[KITred!50, thick, smooth, domain=-4.75:4.75, samples=200] {f(x)};
    \addplot[black!50, thick, dashed] coordinates {(-4, -2) (-4, 2)};
    \addlegendentry{$\tilde{\phi}(x)$};
    \addlegendentry{$\phi(x)$}
    \addlegendentry{Bin edges}
    
    \foreach \i in {0, 1, ..., 7}
    {
        \addplot[KITblue, thick] coordinates {(-4 + \i, {f(-3.5 + \i)}) (-3 + \i,  {f(-3.5 + \i)})};
        \addplot[KITblue, only marks, mark=|, mark size=1.8pt] coordinates {(-3.5 + \i, {f(-3.5 + \i)})};
    }
    \addplot[KITblue, thick] coordinates {(4,{f(3.5)}) (4.75,{f(3.5)})};

    \addplot[KITred, only marks, mark=*, mark size=1.8pt]
      coordinates {(-4,\ha) (-2,\hb) (0,\hc) (2,\hd) (4,\he)};
      
    \addplot[black!60, thick, dashed] coordinates {(-3, -2) (-3, 2)};
    \addplot[black!60, thick, dashed] coordinates {(-2, -2) (-2, 2)};
    \addplot[black!60, thick, dashed] coordinates {(-1, -2) (-1, 2)};
    \addplot[black!60, thick, dashed] coordinates {(0, -2) (0, 2)};
    \addplot[black!60, thick, dashed] coordinates {(1, -2) (1, 2)};
    \addplot[black!60, thick, dashed] coordinates {(2, -2) (2, 2)};
    \addplot[black!60, thick, dashed] coordinates {(3, -2) (3, 2)};
    \addplot[black!60, thick, dashed] coordinates {(4, -2) (4, 2)};
    
    \node[anchor=east, text=KITred] at (axis cs: -4.75, \ha) {$a_0$};
    \node[anchor=east, text=KITred] at (axis cs: -4.75, \hb) {$a_1$};
    \node[anchor=east, text=KITred] at (axis cs: -4.75, \hc) {$a_2$};
    \node[anchor=east, text=KITred] at (axis cs: -4.75, \hd) {$a_3$};
    \node[anchor=east, text=KITred] at (axis cs: -4.75, \he) {$a_4$};
    
    \draw[KITred!50, thick, densely dotted] (-4, \ha) -- (-4.75, \ha);
    \draw[KITred!50, thick, densely dotted] (-2, \hb) -- (-4.75, \hb);
    \draw[KITred!50, thick, densely dotted] (0, \hc) -- (-4.75, \hc);
    \draw[KITred!50, thick, densely dotted] (2, \hd) -- (-4.75, \hd);
    \draw[KITred!50, thick, densely dotted] (4, \he) -- (-4.75, \he);
    
    \node[anchor=north east, font=\small, xshift=4pt, yshift=1pt] at (-4.75, -2) {(a)};
    \node[anchor=north west, font=\scriptsize, fill=white, draw] at (axis description cs: 0, 1) {LUT-KAN};
\end{axis}

\begin{axis}[
name=p2, base,
at={(p1.south east)}, anchor=south west, xshift=0.4cm,
xmin=-4.75, xmax=4.75, ymin=-2.0, ymax=2.0,
xtick={-4,-2,0,2,4},
minor ytick={\ta, \tb, \tc, \td},
yticklabels={},
legend cell align={left},
legend pos=north east,
]
    \addplot[KITblue, thick] coordinates {(-4.75,0) (-4,0)};
    \addplot[black!50, thick, dashed] coordinates {(-4, -2) (-4, 2)};
    \addlegendentry{$\phi(x)$};
    \addlegendentry{Bin edges};
    
    \addplot[KITblue, thick] coordinates {(4,0) (4.75,0)};

    \addplot[KITblue, thick, domain=-4:-2] {\ta + \ma*(x+3)};
    \addplot[KITblue, thick, domain=-2:0]  {\tb + \mb*(x+1)};
    \addplot[KITblue, thick, domain=0:2]   {\tc + \mc*(x-1)};
    \addplot[KITblue, thick, domain=2:4]   {\td + \md*(x-3)};

    \slope{-3}{\ta}{\ma}
    \slope{-1}{\tb}{\mb}
    \slope{1}{\tc}{\mc}
    \slope{3}{\td}{\md}

    \addplot[KITred, only marks, mark=*, mark size=1.8pt]
      coordinates {(-3,\ta) (-1,\tb) (1,\tc) (3,\td)};

    \draw[KITred!50, thick, densely dotted] (-3, \ta) -- (-1.5, \ta);
    \draw[KITred!50, thick, densely dotted] (-1, \tb) -- (0.5, \tb);
    \draw[KITred!50, thick, densely dotted] (1, \tc) -- (2.5, \tc);
    \draw[KITred!50, thick, densely dotted] (1.5, \td) -- (3, \td);

    \node[anchor=west, text=KITred, inner sep=0.4pt, yshift=-1pt] at (axis cs: -3+0.5, \ta+0.25*\ma) {$s_0$};
    \node[anchor=west, text=KITred, inner sep=0.4pt, yshift=-1pt] at (axis cs: -1+0.5, \tb+0.25*\mb) {$s_1$};
    \node[anchor=west, text=KITred, inner sep=0.4pt, yshift=-1pt] at (axis cs: 1+0.5, \tc+0.25*\mc) {$s_2$};
    \node[anchor=west, text=KITred, inner sep=0.4pt, yshift=-1pt] at (axis cs: 3+0.5, \td+0.25*\md) {$s_3$};
    
    \node[anchor=west, text=KITred] at (axis cs: -1.5, \ta) {$h_0$};
    \node[anchor=west, text=KITred] at (axis cs:  0.5, \tb) {$h_1$};
    \node[anchor=west, text=KITred] at (axis cs:  2.5, \tc) {$h_2$};
    \node[anchor=east, text=KITred] at (axis cs:  1.5, \td) {$h_3$};

    \addplot[black!60, thick, dashed] coordinates {(-2, -2) (-2, 2)};
    \addplot[black!60, thick, dashed] coordinates {(0, -2) (0, 2)};
    \addplot[black!60, thick, dashed] coordinates {(2, -2) (2, 2)};
    \addplot[black!60, thick, dashed] coordinates {(4, -2) (4, 2)};

    \node[anchor=north east, font=\small, xshift=4pt, yshift=1pt] at (-4.75, -2) {(b)};
    \node[anchor=north west, font=\scriptsize, fill=white, draw] at (axis description cs: 0, 1) {PWR2-KAN};
\end{axis}

\begin{axis}[
name=p3, base,
at={(p2.south east)}, anchor=south west, xshift=0.4cm,
xmin=-4.75, xmax=4.75, ymin=-2, ymax=2,
xtick={-4, -2, 0, 2, 4},
yticklabels={0},
yticklabel pos=right,
legend pos=south east,
]
    \addplot[KITblue, thick, domain=-2:0] {\mneg*x};
    \addlegendentry{$\phi(x)$};
    
    \addplot[KITblue, thick, domain=0:4]  {\mpos*x};

    \coordinate (A) at (axis cs: -0.5, -0.5*\mneg);
    \coordinate (B) at (axis cs: 0, 0);
    \coordinate (C) at (axis cs: -0.5, 0);
    \path[draw, KITred, thick] (B) -- (C) -- (A);
    \node[anchor=east, text=KITred, inner sep=0] at (axis cs: -0.5, -0.25*\mneg) {$w^-$};
    
    \coordinate (A) at (axis cs: 0.5, 0.5*\mpos);
    \coordinate (B) at (axis cs: 0, 0);
    \coordinate (C) at (axis cs: 0.5, 0);
    \path[draw, KITred, thick] (B) -- (C) -- (A);
    \node[anchor=west, text=KITred, inner sep=0] at (axis cs: 0.55, 0.45*\mpos) {$w^+$};
    
    \node[anchor=north east, font=\small, xshift=4pt, yshift=1pt] at (-4.75, -2) {(c)};
    \node[anchor=north west, font=\scriptsize, fill=white, draw] at (axis description cs: 0, 1) {PWR2-ReLU};
\end{axis}
\end{tikzpicture}
    \caption{Illustration of the multiplier-free activation functions used in (a) LUT-KAN \cite{lutkan}, (b) PWR2-KAN, and (c) PWR2-ReLU. Depicted in red are the trainable parameters, and in blue the activation function value.} 
    \label{fig:functions}
\end{figure}

\noindent Reference~\textbf{LUT-KAN} \cite{lutkan}: During training, $\phi(x)=\sum_{i=0}^{G-1}a_iB(x-x_i)$ with $B(x)=\exp(-(x/\Delta x)^2)$. At deployment, we approximate $\phi(x)$ with a piecewise constant function $\tilde{\phi}(x)$ on a finer grid of $Q(G-1)$ bins of width $d=\Delta x/Q$, taking the value of $\phi(x)$ at each bin center, as shown in Fig.~\ref{fig:functions}~(a). Here, $Q$ is the integer number of bins per $\Delta x$.

\noindent Proposed~\textbf{PWR2-KAN}: Instead of tabulating $\phi(x)$, we use a piecewise affine function of the form \mbox{$\phi(x)=\sum_{i=0}^{G-1}\rect\big(\tfrac{x-x_i}{\Delta x}\big)\big(s_i(x-c_i)+h_i\big)$}, where $\rect(\cdot)$ is the rectangular function, which is 1 on $[0,1]$ and 0 everywhere else, and $c_i=x_i+\Delta x/2$. Thus, in the $i$-th bin, $\phi(x)$ has slope $s_i$ and value $h_i$ at the bin center, as depicted in Fig.~\ref{fig:functions}~(b). Restricting $s_i$ to powers of two turns multiplications into bit shifts, implemented in hardware as wiring. For training, we set $s_i=\mathcal{P}(\tilde{s}_i)$ with $\mathcal{P}(s)=\operatorname{sign}(s)\,2^{\operatorname{round}(\log_2|s|)}$ and use a continuous surrogate $\tilde{s}_i$ in the gradient path, with an identity \ac{STE} \cite{ste}. Discontinuities at the bin edges are handled by an \ac{STE} with a softmax surrogate for the bin selection.

\noindent Proposed~\textbf{PWR2-ReLU}: PWR2-KAN inherits two drawbacks of local basis expansions: each function $\phi(x)$ requires at least $G$ parameters, and $\phi(x)$ vanishes outside the grid. We therefore propose the function \mbox{$\phi(x)=w^+\relu(x)-w^-\relu(-x)$}, i.e., $w^-x$ for $x<0$ and $w^+x$ for $x\geq0$, shown in Fig.~\ref{fig:functions}~(c). This function only has two parameters, which are restricted to powers of two, $w^\pm=\mathcal{P}(\tilde{w}^\pm)$, and are trained via identity \ac{STE}. $\phi(x)$ covers the entire real line with non-zero gradients, and its non-linearity reduces to a sign check, requiring neither multipliers (since $w^\pm$ are powers of two) nor \acp{LUT}. 

\smallskip

Finally, we compare the proposed methods with AdderCNN, a multiplier-free architecture using only additions that was explored for low-complexity O-band \ac{IMDD} equalization \cite{addercnn}, and ShiftAddNet \cite{NEURIPS2020_1cf44d79}, which allows bit shifts.

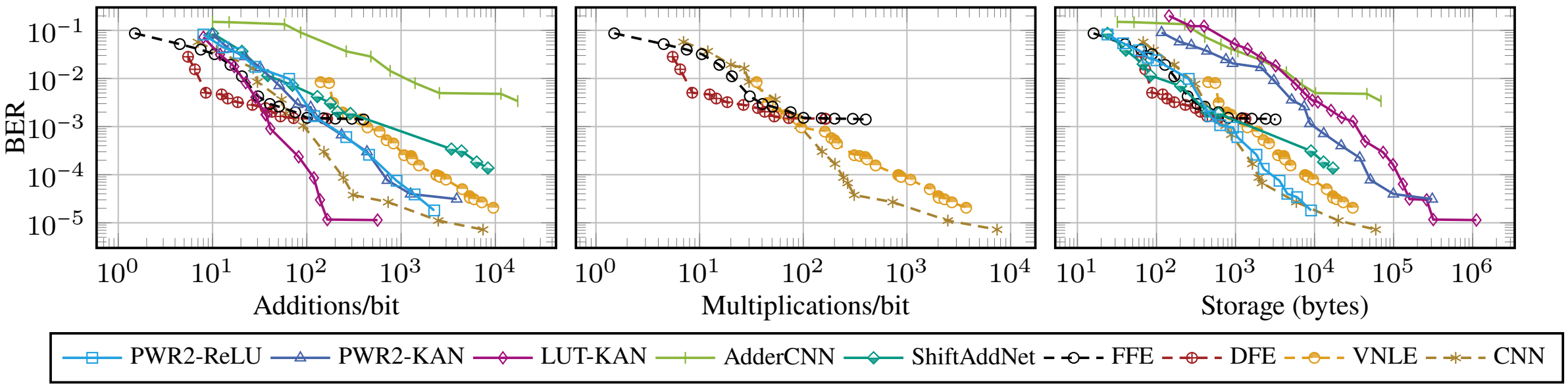
\begin{figure}[b]
    \centering
    \begin{tikzpicture}
    \footnotesize

    \pgfplotsset{
    base/.style={
        width=6.2cm, height=4cm,
        line width=0.7pt,
        ymin=3e-6,ymax=3e-1,
        grid=major,
        ytick={1e-6,1e-5,1e-4,1e-3,1e-2,1e-1,1},
        xlabel shift={-2pt},
        clip mode=individual,
    },
    sub/.style={
    }
    }

    \pgfplotsset{
    ffe/.style={
        kit-gray, densely dashed, mark=o, mark size=1.5pt, mark options={solid, draw opacity=1.0, line width=0.4pt}
    },
    dfe/.style={
        kit-red, densely dashed, mark=oplus, mark size=1.5pt, mark options={solid, draw opacity=1.0, line width=0.4pt}
    },
    volt/.style={
        kit-orange, densely dashed, mark=halfcircle*, mark size=1.5pt, mark options={solid, draw opacity=1.0, fill opacity=0.8, line width=0.4pt}
    },
    conv/.style={
        kit-brown, densely dashed, mark=asterisk, mark size=1.7pt, mark options={solid, draw opacity=1.0, line width=0.4pt}
    },
    pwl/.style={
        kit-cyan, mark=square, mark size=1.5pt, mark options={draw opacity=1.0, line width=0.4pt}
    },
    kan/.style={
        kit-blue, mark=triangle, mark size=1.7pt, mark options={draw opacity=1.0, line width=0.4pt}
    },
    rbf/.style={
        kit-purple, mark=diamond, mark size=1.7pt, mark options={draw opacity=1.0, line width=0.4pt}
    },
    add/.style={
        kit-lightgreen, mark=|, mark size=1.7pt, mark options={draw opacity=1.0, line width=0.4pt}
    },
    shift/.style={
        kit-green, mark=halfsquare*, mark size=1.7pt, mark options={draw opacity=1.0, fill opacity=0.8, line width=0.4pt}
    }
    }
    
    \begin{axis}[
        name=p1, base,
        xmode=log,
        ymode=log,
        ylabel={BER},
        ylabel shift={-5pt},
        xlabel={Additions/bit},
    ]
        \addplot[conv] table {data/add_per_bit_conv.dat};
        \addplot[volt] table {data/add_per_bit_volterra.dat};
        \addplot[dfe] table {data/add_per_bit_dfe.dat};
        \addplot[ffe] table {data/add_per_bit_ffe.dat};
        \addplot[shift] table {data/add_per_bit_shiftadd.dat};
        \addplot[add] table {data/add_per_bit_adder.dat};
        \addplot[rbf] table {data/add_per_bit_rbfkan.dat};
        \addplot[kan] table {data/add_per_bit_kan.dat};
        \addplot[pwl] table {data/add_per_bit_pwlkan.dat};
        
    \end{axis}    
    
    \begin{axis}[
        name=p2, base,
        xmode=log,
        ymode=log,
        at={(p1.south east)}, anchor=south west, xshift=0.2cm,
        xlabel={Multiplications/bit},
        yticklabels={}
    ]
        \addplot[conv] table {data/mult_per_bit_conv.dat};
        \addplot[volt] table {data/mult_per_bit_volterra.dat};
        \addplot[dfe] table {data/mult_per_bit_dfe.dat};
        \addplot[ffe] table {data/mult_per_bit_ffe.dat};
        
    \end{axis}    

    \begin{axis}[
        name=p3, base,
        xmode=log,
        ymode=log,
        at={(p2.south east)}, anchor=south west, xshift=0.2cm,
        xlabel={Storage (bytes)},
        yticklabels={},
        legend columns=9,
        legend style={at={(-0.5408, -0.35)}, anchor=north, legend cell align=left, draw=black, font=\scriptsize},
    ]
        
        \addplot[conv, forget plot] table {data/bytes_conv.dat};
        \addplot[volt, forget plot] table {data/bytes_volterra.dat};
        \addplot[dfe, forget plot] table {data/bytes_dfe.dat};
        \addplot[ffe, forget plot] table {data/bytes_ffe.dat};
        \addplot[shift, forget plot] table {data/bytes_shiftadd.dat};
        \addplot[add, forget plot] table {data/bytes_adder.dat};
        \addplot[rbf, forget plot] table {data/bytes_rbfkan.dat};
        \addplot[kan, forget plot] table {data/bytes_kan.dat};
        \addplot[pwl, forget plot] table {data/bytes_pwlkan.dat};

        \addlegendimage{pwl}
        \addlegendentry{PWR2-ReLU}
        \addlegendimage{kan}
        \addlegendentry{PWR2-KAN}
        \addlegendimage{rbf}
        \addlegendentry{LUT-KAN}
        \addlegendimage{add}
        \addlegendentry{AdderCNN}
        \addlegendimage{shift}
        \addlegendentry{ShiftAddNet}
        \addlegendimage{ffe}
        \addlegendentry{FFE}
        \addlegendimage{dfe}
        \addlegendentry{DFE}
        \addlegendimage{volt}
        \addlegendentry{VNLE}
        \addlegendimage{conv}
        \addlegendentry{CNN}
        
    \end{axis}    
\end{tikzpicture}
    \caption{Pareto fronts for the considered equalizer architectures, tested in a 2.2~km C-band experiment at an ROP of 2~dBm. BER averaged over 10 sequences, measured using the test portion of the recorded sequences.}
    \label{fig:paretos}
\end{figure}

\section{Experimental Results and Discussion}

To evaluate the proposed equalizers, we use experimental data from a 112~Gb/s PAM4 C-band upstream PON transmission, recorded in previous work \cite{kanfischer}. A 1540~nm optical carrier was modulated by a low-cost \ac{EAM} and transmitted over 2.2~km of \ac{SSMF}. With a \ac{CD} coefficient of $16.3\,\text{ps}/(\text{nm}\cdot\text{km})$, the link accumulates approximately $35.9\,\text{ps}/\text{nm}$ of dispersion. A \ac{VOA} at the receiver sets the \ac{ROP}. The dataset covers \ac{ROP} values from $-30$\,dBm to $2$\,dBm in 1\,dB steps. For each \ac{ROP}, 30 sequences of $2.9\cdot 10^6$ PAM4 symbols were captured at 2~\ac{sps}. We used 10 sequences for the Pareto search and 20 for the \ac{ROP} sweep. During training, the equalizers process blocks of 360 symbols in a convolutional sliding-window fashion. The network weights are updated once per block, for 7600 updates. The final 500 blocks of every sequence are held out for testing. All models are trained with the \ac{MSE} loss and a custom \ac{LR} schedule with a warm-up phase followed by cosine decay.

To extract the Pareto fronts, we constructed a comprehensive search space by randomly sampling key parameters within pre-defined ranges for each architecture. For \ac{FFE} and \ac{DFE}, this corresponds to the filter sizes, whereas for the \ac{VNLE}, it refers to the memory length per order. For the remaining layered convolutional-style models, we tuned the kernel sizes, number of hidden channels, and number of layers. Model complexity was assessed via the number of additions/bit and multiplications/bit along with total storage in bytes.

Fig.~\ref{fig:paretos} illustrates the Pareto fronts for each architecture in terms of \ac{BER} and complexity, for an \ac{ROP} of 2~dBm. The performance of the proposed architectures, PWR2-KAN and PWR2-ReLU, scales well with complexity, reaching a \ac{BER} below $4\cdot 10^{-5}$ for the most complex models. Notably, both proposed architectures require fewer additions and storage than a \ac{VNLE}, while performing zero multiplications. Among the reference multiplier-free methods, despite their good performance in terms of additions/bit, LUT-KANs require around two orders of magnitude more storage compared to the proposed PWR2-ReLU. Furthermore, we outperform AdderCNNs and ShiftAddNets at a fixed complexity.

We evaluated all candidate architectures across the recorded \ac{ROP} range, as shown in Fig.~\ref{fig:deployment}. Using two representative target \acp{BER} of $2\cdot 10^{-3}$ and $10^{-4}$, we selected, from each Pareto front, the lowest-complexity model meeting each target; these configurations are listed in Table~\ref{tab:selected_costs}. The \ac{BER} over \ac{ROP} curves use other measurements than the ones used for the Pareto fronts, so a small offset from the targets is expected. At the $2\cdot 10^{-3}$ \ac{BER} target, PWR2-KAN offers the best trade-off between additions and storage among the multiplier-free architectures, with 122 additions per bit and 8,996 bytes of storage; LUT-KAN needs fewer additions, but requires 31,248 bytes. For the same \ac{BER} target, the \ac{DFE} architecture has the lowest complexity among the multiplier-based architectures, with 52.5 additions and multiplications/bit and 440 bytes. For the more demanding $10^{-4}$ \ac{BER} target, the proposed PWR2-ReLU architecture stands out with only 896.5 additions/bit and 3,604 bytes of storage---fewer operations and less storage than a \ac{VNLE} designed for the same \ac{BER} target, which is reached by neither an \ac{FFE} nor a \ac{DFE}. The irregular ShiftAddNet curves in Fig.~\ref{fig:deployment} result from convergence failures in at least one of the 20 sequences.

\begin{figure}[t]
    \begin{minipage}[c]{0.45\textwidth}
        \setlength{\tabcolsep}{2pt}
        \scriptsize
        \centering
        \captionof{table}{Architecture costs at each target \ac{BER} (storage in bytes).}
        
        \begin{tabular}{lrrrrrr}
            \toprule
            & \multicolumn{3}{c}{$\text{\ac{BER}}@2\,\text{dBm}=2\cdot 10^{-3}$} & \multicolumn{3}{c}{$\text{\ac{BER}}@2\,\text{dBm}=10^{-4}$} \\
            \cmidrule(lr){2-4}\cmidrule(lr){5-7}
            Architecture & add/bit & mult/bit & storage & add/bit & mult/bit & storage \\
            \midrule
            PWR2-ReLU & 120.0\phantom{$^{\dagger}$} & 0.0\phantom{$^{\dagger}$} & 478\phantom{$^{\dagger}$} & 896.5\phantom{$^{\dagger}$} & 0.0\phantom{$^{\dagger}$} & 3,604\phantom{$^{\dagger}$} \\
            PWR2-KAN & 122.0\phantom{$^{\dagger}$} & 0.0\phantom{$^{\dagger}$} & 8,996\phantom{$^{\dagger}$} & 716.0\phantom{$^{\dagger}$} & 0.0\phantom{$^{\dagger}$} & 56,066\phantom{$^{\dagger}$} \\
            LUT-KAN & 36.5\phantom{$^{\dagger}$} & 0.0\phantom{$^{\dagger}$} & 31,248\phantom{$^{\dagger}$} & 119.0\phantom{$^{\dagger}$} & 0.0\phantom{$^{\dagger}$} & 223,268\phantom{$^{\dagger}$} \\
            AdderCNN & 17,277.0$^{\dagger}$ & 0.0$^{\dagger}$ & 69,220$^{\dagger}$ & 17,277.0$^{\dagger}$ & 0.0$^{\dagger}$ & 69,220$^{\dagger}$ \\
            ShiftAddNet & 290.0\phantom{$^{\dagger}$} & 0.0\phantom{$^{\dagger}$} & 608\phantom{$^{\dagger}$} & 8,338.0$^{\dagger}$ & 0.0$^{\dagger}$ & 17,092$^{\dagger}$ \\
            FFE & 75.5\phantom{$^{\dagger}$} & 75.5\phantom{$^{\dagger}$} & 608\phantom{$^{\dagger}$} & 400.5$^{\dagger}$ & 400.5$^{\dagger}$ & 3,208$^{\dagger}$ \\
            DFE & 52.5\phantom{$^{\dagger}$} & 52.5\phantom{$^{\dagger}$} & 440\phantom{$^{\dagger}$} & 164.5$^{\dagger}$ & 164.5$^{\dagger}$ & 1,336$^{\dagger}$ \\
            VNLE & 240.0\phantom{$^{\dagger}$} & 55.5\phantom{$^{\dagger}$} & 772\phantom{$^{\dagger}$} & 2,360.0\phantom{$^{\dagger}$} & 823.5\phantom{$^{\dagger}$} & 7,556\phantom{$^{\dagger}$} \\
            CNN & 60.0\phantom{$^{\dagger}$} & 60.0\phantom{$^{\dagger}$} & 492\phantom{$^{\dagger}$} & 244.0\phantom{$^{\dagger}$} & 244.0\phantom{$^{\dagger}$} & 1,972\phantom{$^{\dagger}$} \\
            \bottomrule
        \end{tabular}
          \par\smallskip\scriptsize $^{\dagger}$No configuration of this family reaches the \ac{BER} target; the most complex configuration on its Pareto front is shown.
        \label{tab:selected_costs}
    \end{minipage}
    \hfill
    \begin{minipage}[c]{0.51\textwidth}
        \centering
        \begin{tikzpicture}
    \footnotesize

    \pgfplotsset{
    base/.style={
        width=6.1cm, height=4cm,
        line width=0.7pt,
        ymax=5e-1,
        grid=major,
        xlabel shift={-2pt},
        clip mode=individual,
    }
    }

    \pgfplotsset{
    ffe/.style={
        kit-gray, densely dashed, mark=o, mark size=1.5pt, mark options={solid, draw opacity=1.0, line width=0.4pt}
    },
    dfe/.style={
        kit-red, densely dashed, mark=oplus, mark size=1.5pt, mark options={solid, draw opacity=1.0, line width=0.4pt}
    },
    volt/.style={
        kit-orange, densely dashed, mark=halfcircle*, mark size=1.5pt, mark options={solid, draw opacity=1.0, fill opacity=0.8, line width=0.4pt}
    },
    conv/.style={
        kit-brown, densely dashed, mark=asterisk, mark size=1.7pt, mark options={solid, draw opacity=1.0, line width=0.4pt}
    },
    pwl/.style={
        kit-cyan, mark=square, mark size=1.5pt, mark options={solid, draw opacity=1.0, line width=0.4pt}
    },
    kan/.style={
        kit-blue, mark=triangle, mark size=1.7pt, mark options={solid, draw opacity=1.0, line width=0.4pt}
    },
    rbf/.style={
        kit-purple, mark=diamond, mark size=1.7pt, mark options={solid, draw opacity=1.0, line width=0.4pt}
    },
    add/.style={
        kit-lightgreen, mark=|, mark size=1.7pt, mark options={solid, draw opacity=1.0, line width=0.4pt}
    },
    shift/.style={
        kit-green, mark=halfsquare*, mark size=1.7pt, mark options={solid, draw opacity=1.0, fill opacity=0.8, line width=0.4pt}
    },
    }
    \tikzset{
    th1/.style={
        black!80, dashed, line width=0.7
    }
    }
    \begin{axis}[
        name=p1, base,
        xticklabels={},
        ymode=log,
        ymin=2e-4,
        ylabel={BER},
        ylabel shift={-5pt},
        xmin=-30, xmax=2,
        minor x tick num=4,
        legend style={at={(1.02, 1.005)}, anchor=north west, legend cell align=left, draw=black, font=\scriptsize},
    ]
        \addplot[shift, forget plot] table {data/2e-3/shiftadd.dat};
        \addplot[conv, forget plot] table {data/2e-3/conv.dat};
        \addplot[volt, forget plot] table {data/2e-3/volterra.dat};
        \addplot[dfe, forget plot] table {data/2e-3/dfe.dat};
        \addplot[ffe, forget plot] table {data/2e-3/ffe.dat};
        \addplot[add, forget plot] table {data/2e-3/adder.dat};
        \addplot[rbf, forget plot] table {data/2e-3/rbfkan.dat};
        \addplot[kan, forget plot] table {data/2e-3/kan.dat};
        \addplot[pwl, forget plot] table {data/2e-3/pwlkan.dat};
        \draw [th1] (axis cs:-30, 0.002) -- (axis cs:2, 0.002);

        \node[anchor=south west, font=\footnotesize] at (axis cs: -29.5, 0.002) {$2\cdot 10^{-3}$};
        
        \addlegendimage{pwl}
        \addlegendentry{PWR2-ReLU}
        \addlegendimage{kan}
        \addlegendentry{PWR2-KAN}
        \addlegendimage{rbf}
        \addlegendentry{LUT-KAN}
        \addlegendimage{add}
        \addlegendentry{AdderCNN}
        \addlegendimage{shift}
        \addlegendentry{ShiftAddNet}
        \addlegendimage{ffe}
        \addlegendentry{FFE}
        \addlegendimage{dfe}
        \addlegendentry{DFE}
        \addlegendimage{volt}
        \addlegendentry{VNLE}
        \addlegendimage{conv}
        \addlegendentry{CNN}
        
        \node[anchor=north east, font=\small, fill=white, inner sep=1pt] at (axis description cs: -0.05, 1.10) {(a)};
    \end{axis}
    \begin{axis}[
        name=p2, base,
        at={(p1.south west)}, anchor=north west, yshift=-0.2cm,
        ymode=log,
        ymin=2e-5,
        xmin=-30, xmax=2,
        minor x tick num=4,
        ytick={1e-5,1e-4,1e-3,1e-2,1e-1,1},
        xlabel={ROP (dBm)},
        ylabel={BER},
        ylabel shift={-5pt},
    ]
        \addplot[shift] table {data/1e-4/shiftadd.dat};
        \addplot[conv] table {data/1e-4/conv.dat};
        \addplot[volt] table {data/1e-4/volterra.dat};
        \addplot[dfe] table {data/1e-4/dfe.dat};
        \addplot[ffe] table {data/1e-4/ffe.dat};
        \addplot[rbf] table {data/1e-4/rbfkan.dat};
        \addplot[kan] table {data/1e-4/kan.dat};
        \addplot[pwl] table {data/1e-4/pwlkan.dat};
        \draw [th1] (axis cs:-30, 0.0001) -- (axis cs:2, 0.0001);
        
        \node[anchor=south west, font=\footnotesize] at (axis cs: -29.5, 0.0001) {$10^{-4}$};
        
        \node[anchor=north east, font=\small, fill=white, inner sep=1pt] at (axis description cs: -0.05, 1.10) {(b)};
    \end{axis}
\end{tikzpicture}
    \end{minipage}
    
    \begin{minipage}[t]{0.45\textwidth}
    \end{minipage}
    \hfill
    \begin{minipage}[t]{0.51\textwidth}
        \centering
        \captionsetup{width=\linewidth}
        \vspace{-0.2cm}
        \captionof{figure}{\ac{BER} over \ac{ROP} performance of models from the Pareto fronts at the targets (a) $\text{\ac{BER}}@2\,\text{dBm}=2\cdot 10^{-3}$, (b) $\text{\ac{BER}}@2\,\text{dBm}=10^{-4}$.}
        \label{fig:deployment}
    \end{minipage}
\end{figure}

\section{Conclusion}

We showed that the proposed multiplier-free equalizers require far less storage than existing multiplier-free architectures, while meeting \ac{BER} targets that \acp{FFE}, \acp{DFE}, AdderCNNs, and ShiftAddNets cannot reach. Specifically, the proposed PWR2-ReLU architecture equalized a 112~Gb/s PAM4 C-band signal over a 2.2~km fiber with zero multiplications, 896.5 additions/bit, and 3,604 bytes of storage, reaching a BER of $10^{-4}$ at an ROP of 2~dBm.

\vspace*{2ex}
\footnotesize 

\vspace*{-1ex}
\footnotesize 
\bibliography{IEEEabrv, sample}

\end{document}